\documentclass[%
reprint,
superscriptaddress,
 amsmath,amssymb,
 aps,
]{revtex4-2}

\usepackage{graphicx}
\usepackage{dcolumn}
\usepackage{bm}

\usepackage[utf8]{inputenc}
\usepackage[T1]{fontenc}
\usepackage{mathptmx}
\usepackage{etoolbox}
\usepackage{xcolor}
\usepackage[dvipsnames]{xcolor}
\usepackage{soul}
\usepackage[normalem]{ulem}

\makeatletter
\def\@email#1#2{%
 \endgroup
 \patchcmd{\titleblock@produce}
  {\frontmatter@RRAPformat}
  {\frontmatter@RRAPformat{\produce@RRAP{*#1\href{mailto:#2}{#2}}}\frontmatter@RRAPformat}
  {}{}
}%
\makeatother
\begin{document}

\preprint{AIP/123-QED}

\title{Superconductivity in reduced-thickness V$_3$Si films on silicon-on-insulator substrates}

\author{Elica Anne Heredia}
\affiliation{International College of Semiconductor Technology, National Yang Ming Chiao Tung University, Hsinchu 30010, Taiwan}

\author{Yin-Ju Chen}
\affiliation{International College of Semiconductor Technology, National Yang Ming Chiao Tung University, Hsinchu 30010, Taiwan}

\author{Ru-Ying Hung}
\affiliation{International College of Semiconductor Technology, National Yang Ming Chiao Tung University, Hsinchu 30010, Taiwan}

\author{Yu-Ting~Hung}
\affiliation{International College of Semiconductor Technology, National Yang Ming Chiao Tung University, Hsinchu 30010, Taiwan}

\author{Yao-Jen Lee}
\affiliation{Institute of Pioneer Semiconductor Innovation, National Yang Ming Chiao Tung University, Taiwan}

\author{Shao-Pin Chiu}
\affiliation{Department of Physics, Fu Jen Catholic University, Taipei 24205, Taiwan}

\author{Sheng-Shiuan Yeh}
\affiliation{International College of Semiconductor Technology, National Yang Ming Chiao Tung University, Hsinchu 30010, Taiwan}\

\affiliation{Center for Emergent Functional Matter Science, National Yang Ming Chiao Tung University, Hsinchu 30010, Taiwan}

\date{\today}

\begin{abstract}

Superconducting V$_3$Si is a promising platform for silicon-integrated superconducting electronics because of its high critical temperature, large upper critical field, and ability to form directly on silicon substrates. In particular, silicidation on silicon-on-insulator (SOI) substrates naturally yields a superconductor-on-insulator geometry, providing a useful platform for future fabrication and integration of silicon-based superconducting devices. Although reduced thickness can be advantageous for compact high-impedance resonators and related kinetic-inductance-based quantum circuits, as well as for practical circuit integration, the superconducting properties of SOI-derived V$_3$Si-based silicide layers in the reduced-thickness regime have not been systematically established. Here, we extend SOI-based silicidation to reduced thicknesses and investigate the superconducting properties of the resulting V$_3$Si-containing silicide films. The reacted silicide layers are estimated to be $\sim22$ and 37~nm thick, representing upper bounds on the V$_3$Si phase thicknesses. The films exhibit $T_{\mathrm{c}}\sim11$--13~K, $H_{\mathrm{c2}}(0)\sim18$--20~T, and a lower-bound $J_{\mathrm{sw}}\sim4\times10^{5}$~A/cm$^2$ at 7~K, and are in the deep type-II regime. These results establish that the characteristic superconducting performance of SOI-derived V$_3$Si-based silicide films can be retained in a reduced-thickness regime, supporting further investigation of this material platform for silicon-based cryogenic and superconducting device applications.
\end{abstract}

\maketitle


Large-scale quantum and cryogenic electronic systems require materials platforms that can support low-dissipation interconnects and enable closer integration between superconducting components and silicon-based circuitry \cite{Xue2021,Jeong2024}. One promising strategy is to place cryogenic control, readout, and interconnect circuitry closer to the active device layer in order to reduce wiring complexity, power dissipation, and thermal load between room-temperature electronics and low-temperature stages \cite{Xue2021}. In this context, superconducting thin films are attractive because their dissipationless dc transport below the superconducting transition can alleviate routing resistance and self-heating in cryogenic environments \cite{Jeong2024}. Superconducting silicides are particularly appealing for such applications because they combine superconductivity with direct formation on silicon substrates, offering a natural route toward superconducting functionality on silicon platforms \cite{Chiu2024}. Among them, A15-phase V$_3$Si is especially attractive because of its relatively high superconducting transition temperature and large upper critical field \cite{Hardy1954,Otto1969}. These properties may enable silicon-based cryogenic devices to operate at several kelvin and under finite magnetic fields without requiring sub-kelvin refrigeration. In addition, V$_3$Si is generally regarded as a conventional $s$-wave superconductor, although multiband effects have also been discussed in the literature \cite{Zehetmayer2014,Sato2016}.

\begin{figure*}[!t]
	\centering    \includegraphics[width=0.85\linewidth]{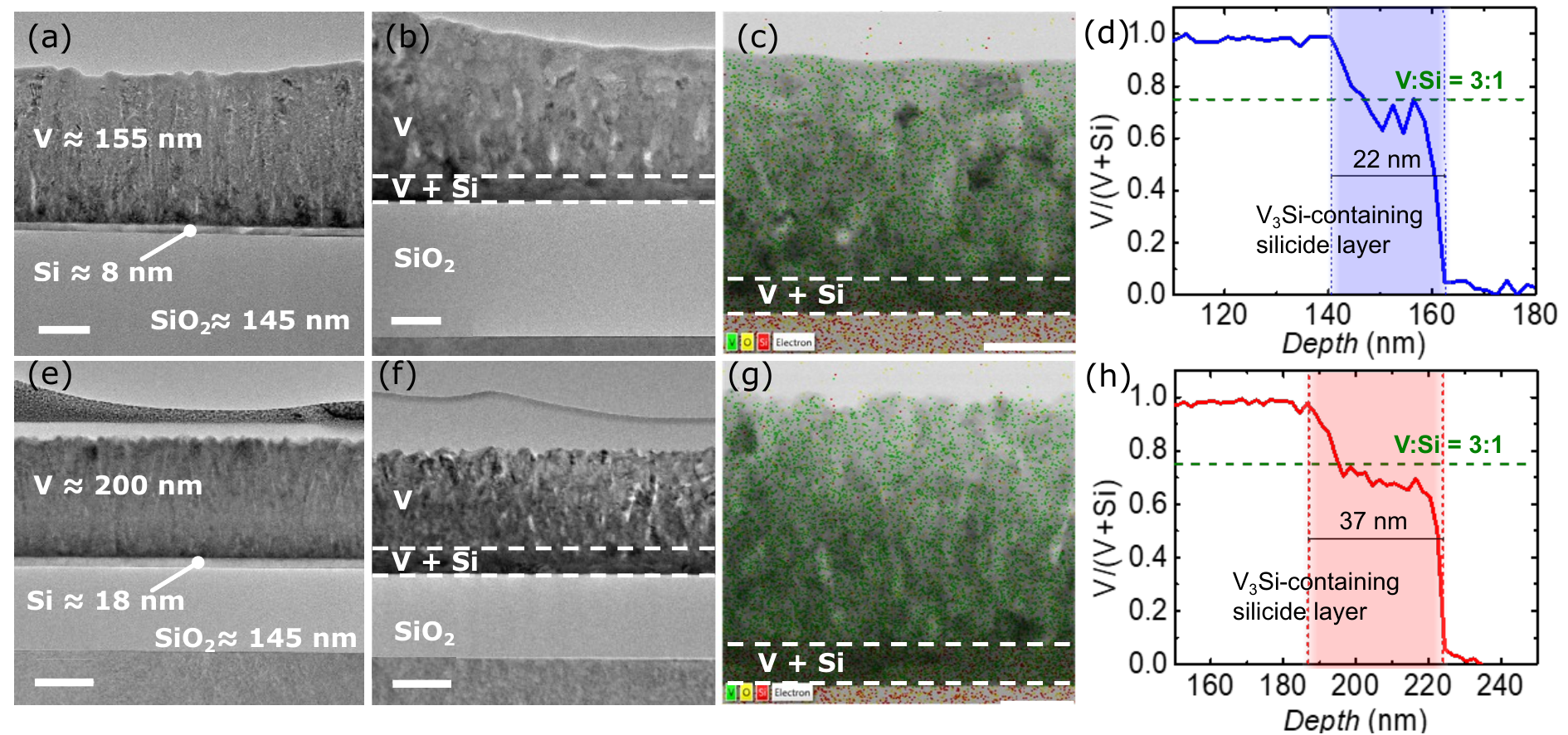} 
    \caption{(a, e) Cross-sectional TEM images of Samples~A and B before annealing, respectively, and (b, f) corresponding images after annealing at $730~^\circ\mathrm{C}$. (c, g) EDS elemental maps of the annealed samples, and (d, h) corresponding quantitative EDS profiles. The white scale bars represent 50~nm in (a)--(c) and (g), and 100~nm in (e) and (f).}
	\label{fig_1}                 
\end{figure*}

V$_3$Si thin films have been synthesized by electron-beam co-evaporation of V and Si \cite{Orlando1979}, magnetron sputtering from a stoichiometric target \cite{Michikami1982,Vethaak2021}, molecular beam epitaxy \cite{Croke1988}, and solid-phase reaction of deposited V with SiO$_2$ \cite{Oya1982,Tu1973,Krautle1974,Wang1989,Chu1978,Gessesew2025}. Recently, Zhang et al.\ reported a silicon-on-insulator (SOI)-based silicidation approach in which the thin Si device layer serves as a limited Si source, favoring the formation of superconducting V$_3$Si \cite{Zhang2021}. This approach naturally yields a superconductor-on-insulator geometry, making it attractive for silicon-integrated superconducting device applications. Using a 20-nm-thick Si device layer, Zhang et al.\ obtained an approximately 50-nm-thick V$_3$Si layer. Reducing the superconducting film thickness can increase the sheet kinetic inductance \cite{Annunziata2010}, making thin superconducting films attractive for compact high-impedance resonators and related kinetic-inductance-based quantum circuits \cite{Grunhaupt2019,Maleeva2018}. Such thickness reduction can also shorten the RIE time required to reach the underlying dielectric and reduce device topography, thereby mitigating plasma damage and improving dielectric conformality and step coverage \cite{Shin1996,Lan2003}. However, in this reduced-thickness regime, key superconducting performance metrics for SOI-derived V$_3$Si-based silicide layers, particularly the upper critical field $H_{\mathrm{c2}}(0)$ and current-carrying capability, remain insufficiently established \cite{Manzo2025}. Importantly, this thickness reduction is not simply geometric thinning of a pre-existing homogeneous V$_3$Si film. Because the superconducting layer is formed through solid-state silicidation, reducing the available Si changes the reactant supply. Phase formation and microstructure in the V-Si system are sensitive to reaction conditions and diffusion environment \cite{Milanese2002}, as well as to the thickness of the reacting layer \cite{Sorimachi1987}. This reduction may therefore alter the phase constitution and structural properties of the resulting silicide. Moreover, thickness-dependent suppression of superconductivity has been reported in other V$_3$Si thin-film systems \cite{Michikami1982,Vethaak2021}. Consequently, the superconducting properties demonstrated in the thicker SOI-derived structure \cite{Zhang2021} cannot be assumed \textit{a priori} to be preserved in this reduced-thickness regime. In this work, we extend the SOI-based silicidation approach \cite{Zhang2021} by reducing the Si supply layer to form thinner V$_3$Si-based superconducting layers. We grow V$_3$Si films with estimated upper-bound thicknesses of $\sim22$ and $\sim37$~nm and characterize the switching current density $J_{\mathrm{sw}}(T)$ and $H_{\mathrm{c2}}(T)$, from which $H_{\mathrm{c2}}(0)$ and $\xi_{\mathrm{GL}}(0)$ are obtained. These samples have reacted-layer thicknesses among the smallest reported for SOI-derived V$_3$Si-based silicide films \cite{Manzo2025,Zhang2021}. Notably, our results extend the characterization of $H_{\mathrm{c2}}(0)$ and $J_{\mathrm{sw}}(T)$ to this reduced-thickness regime, while demonstrating that the films retain $T_{\mathrm{c}}\approx11$--13~K, $H_{\mathrm{c2}}(0)\approx18$--20~T, and substantial current-carrying capability.

Our growth method is based on the solid-phase reaction approach reported in Ref.~\onlinecite{Zhang2021}. To obtain V$_3$Si films in the reduced-thickness regime, we prepared SOI substrates with thinned top-Si layers. The lightly $p$-doped SOI wafers (Soitec) had an initial top-Si thickness of $\approx 70$~nm. The top Si layer was then thinned by standard cleaning, a 60 s dip in dilute HF, prolonged wet oxidation in a vertical furnace, and subsequent removal of the grown oxide using pure BOE, yielding final top-Si thicknesses of $\approx 8$~nm and $\approx 18$~nm [Fig.~1(a) and (e)]. A V layer with $t_{\mathrm{V}}\sim150$--$250~\mathrm{nm}$ was thermally evaporated onto the HF-cleaned top Si at a base pressure of $\sim2\times10^{-6}\,\mathrm{Torr}$. Silicidation was then performed by thermal annealing for 15~min at $\sim1\times10^{-6}\,\mathrm{Torr}$. Stoichiometric formation of V$_3$Si requires $t_{\mathrm{V}}\approx2.1\,t_{\mathrm{Si}}$ and yields $t_{\mathrm{V_3Si}}\approx2.6\,t_{\mathrm{Si}}$. We intentionally deposited V well above this requirement to maintain V-rich conditions favorable for V$_3$Si formation \cite{Zhang2021}. For annealing-temperature optimization, samples were annealed at $\sim700$--$800\,^{\circ}\mathrm{C}$ and characterized by van der Pauw $R_{\mathrm{s}}(T)$ measurements. The highest measured transition midpoint, $\sim13.5~\mathrm{K}$, was obtained after annealing at $730\,^{\circ}\mathrm{C}$ (see the Supplementary Material). Figures~1(b) and~1(f) show cross-sectional TEM images of films formed on SOI substrates with $\approx8$- and $\approx18$-nm-thick top-Si layers after annealing at $730\,^{\circ}\mathrm{C}$, with the corresponding EDS maps shown in Figs.~1(c) and~1(g). The Si device layers are fully consumed, leaving the vanadium silicide directly on the SiO$_2$ layer. A residual V overlayer remains on the vanadium silicide, consistent with Ref.~\onlinecite{Zhang2021}. The unchanged SiO$_2$ thickness after annealing indicates that silicidation is confined to the Si device layer with negligible reaction of the underlying oxide. 

\begin{figure}
	\centering
	\includegraphics[width=0.9 \linewidth]{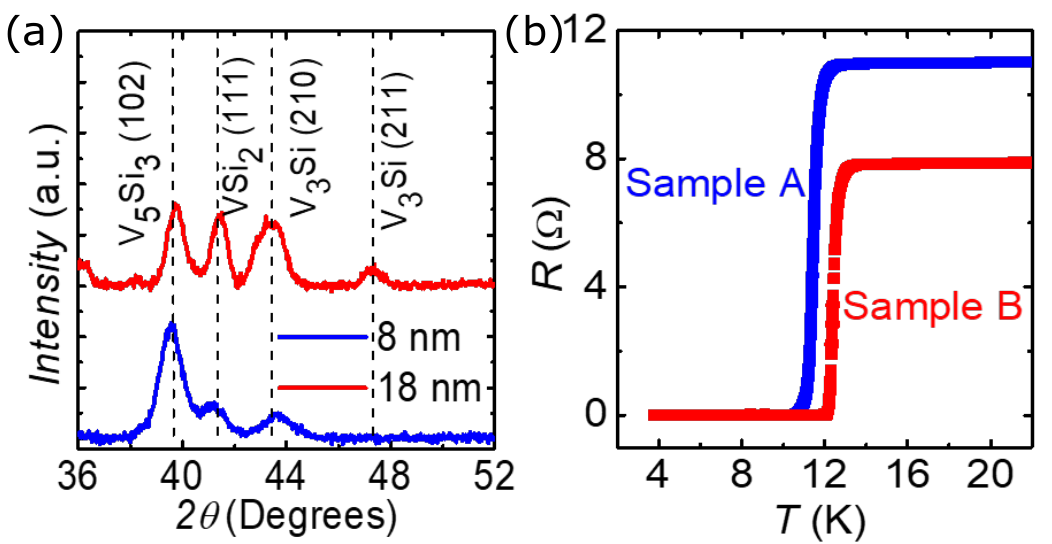}
	\caption{(a) X-ray diffraction patterns of the annealed films formed on SOI substrates with top Si layer thicknesses of 8 and 18~nm. (b) Low-temperature $R(T)$ of Samples A and B.}
	\label{fig_2}
\end{figure}

Figures~1(d) and~1(h) show the EDS-derived $V/(V+\mathrm{Si})$ depth profiles for the 8- and 18-nm SOI samples annealed at $730~^{\circ}\mathrm{C}$, while Fig.~2(a) shows the corresponding XRD patterns. Both samples contain V$_3$Si together with V$_5$Si$_3$ and VSi$_2$. A similar coexistence of V$_3$Si, VSi$_2$, and V$_5$Si$_3$ phases was observed in the XRD patterns reported by Zhang \textit{et al.}~\cite{Zhang2021}. The EDS profiles in Figs.~1(d) and~1(h) show that the V atomic fraction falls below the stoichiometric value of 0.75 across substantial portions of the reacted layers, consistent with the presence of Si-rich silicide phases indicated by XRD. Together, the EDS and XRD results show that the films are compositionally nonuniform, multiphase V$_3$Si-containing silicide layers rather than phase-pure V$_3$Si. Because V$_5$Si$_3$ and VSi$_2$ remain metallic and nonsuperconducting down to at least 2~K~\cite{Nava1986}, they may contribute to the normal-state conductance but do not account for the superconducting transitions observed near 13~K, which we attribute primarily to V$_3$Si. The V$_3$Si-containing silicide layers are estimated to be $\sim22$ and 37~nm thick on the 8- and 18-nm SOI substrates, respectively [Figs.~1(d) and~1(h)]. Because secondary silicide phases are present, these values represent upper bounds on the V$_3$Si thicknesses. Notably, the $\sim22$-nm upper-bound thickness is below the $\sim50$~nm reported by Zhang \textit{et al.} \cite{Zhang2021} and comparable to V$_3$Si-containing structures formed by SOI conversion \cite{Manzo2025}. The film on the 18-nm SOI substrate shows stronger V$_3$Si (210) and (211) reflections, whereas the 8-nm sample exhibits weaker V$_3$Si diffraction and no resolved (211) peak. This difference suggests stronger texture selection in the thinner sample, possibly due to greater strain constraint, while the thicker Si layer may permit partial strain relaxation and multiple V$_3$Si texture components. Using the Scherrer formula \cite{cullity1986,patterson1939}, we estimate the V$_3$Si crystallite sizes in both films to be approximately 7~nm from the FWHM of the V$_3$Si (210) diffraction peak. For comparison, the corresponding peak in the $\sim50$-nm-thick V$_3$Si layer of Ref.~\onlinecite{Zhang2021} is narrower and yields a larger Scherrer-estimated crystallite size of approximately 15~nm under comparable assumptions. The smaller crystallite size in our samples may reflect the reduced reacted-layer thickness, although processing conditions and other structural factors may also contribute. Together, our broader diffraction peaks and smaller Scherrer-estimated crystallite sizes provide evidence of microstructural differences between our reduced-thickness films and the thicker structure reported in Ref.~\onlinecite{Zhang2021}, indicating that reducing the Si supply does not simply yield a geometrically scaled version of the thicker structure. For $H_{\mathrm{c2}}(T)$ and $J_{\mathrm{sw}}(T)$ measurements, V was deposited through a 2~mm $\times$ 1~mm shadow-mask slit and annealed at $730\,^{\circ}\mathrm{C}$. The resulting films are denoted Sample~A and Sample~B for the 8- and 18-nm SOI substrates, respectively. Four-probe transport and magnetoresistance measurements were performed in liquid-He and cryogen-free $^3$He cryostats.


Figure~2(b) shows the $R(T)$ curves of Samples~A and B, with measured midpoint temperatures $T_{\mathrm{mid}}$ of 11.5 and 12.5~K, respectively. Because the residual V overlayer remains normal and acts as a parallel conduction channel, these $T_{\mathrm{mid}}$ values do not directly represent the $T_{\mathrm{c}}$ of the V$_3$Si-containing silicide layer, with $T_{\mathrm{c}}$ defined as the temperature at which the silicide resistance reaches 50\% of its normal-state value. We therefore model the two layers as parallel conduction channels and extract the temperature-dependent conductance of the V$_3$Si-containing silicide layer, $G_{\mathrm{V_3Si}}(T)$, using a physically motivated range for its effective normal-state resistivity, $\rho_{\mathrm{V_3Si}}^{\mathrm{N}}$ (see the Supplementary Material). We note that this model accounts for electrical shunting by the residual V overlayer but does not provide a microscopic treatment of the V/V$_3$Si proximity effect, which would require additional interface and bilayer parameters. We obtain $T_{\mathrm{c}}=11.9\pm0.4$ and $12.7\pm0.4$~K for the silicide layers in Samples~A and B, respectively (see the Supplementary Material). These values closely agree with the corresponding $T_{\mathrm{mid}}$ values from Fig.~2(a), indicating that $T_{\mathrm{mid}}$ provides a reasonable approximation to $T_{\mathrm{c}}$. Superconductivity with $T_{\mathrm{c}} \sim 11$--13~K is thus retained in the reduced-thickness regime. In our samples, $T_{\mathrm{c}}$ increases from 11.9 to 12.7~K as the reacted-layer thickness increases from approximately 22 to 37~nm. Zhang et al.\ reported $T_{\mathrm{c}}=13.4$~K for an approximately 50-nm-thick V$_3$Si layer under comparable annealing conditions \cite{Zhang2021}. Together, these results suggest a possible trend toward higher $T_{\mathrm{c}}$ with increasing thickness, although other structural and processing differences may also contribute. Our $T_{\mathrm{c}}$ values remain below the $\sim17$~K reported for high-quality V$_3$Si \cite{Hardy1954,Otto1969}. We note that those studies used substantially different preparation routes, including $\sim1500~^{\circ}\mathrm{C}$ thermal treatment of compressed metal-Si powders \cite{Hardy1954} and vapor-phase diffusion of a 0.5-mm-diameter V$_3$Si/V wire followed by annealing at $1000~^{\circ}\mathrm{C}$ for 5~h \cite{Otto1969}. These processing conditions are not readily compatible with modern planar semiconductor fabrication. For comparison, Croke \textit{et al.} \cite{Croke1988} grew 50--100-nm-thick V$_3$Si films on Si by MBE, but epitaxy was not achieved and the films remained polycrystalline, with an optimum $T_{\mathrm{c}}$ of 12.5~K, comparable to our values. Our lower $T_{\mathrm{c}}$ relative to the $\sim17$~K reported for high-quality V$_3$Si likely reflects defects, off-stoichiometry, compositional nonuniformity, and the presence of secondary V$_5$Si$_3$ and VSi$_2$ phases. Nevertheless, our samples exhibit $T_{\mathrm{c}}$ values comparable to the $\sim12$--15~K reported for V$_3$Si films formed by solid-phase reaction on SOI or SiO$_2$ substrates \cite{Oya1982,Zhang2021,Gessesew2025,Manzo2025}, despite the comparatively small V$_3$Si phase thicknesses.

\begin{figure}

\includegraphics[width=1 \linewidth]{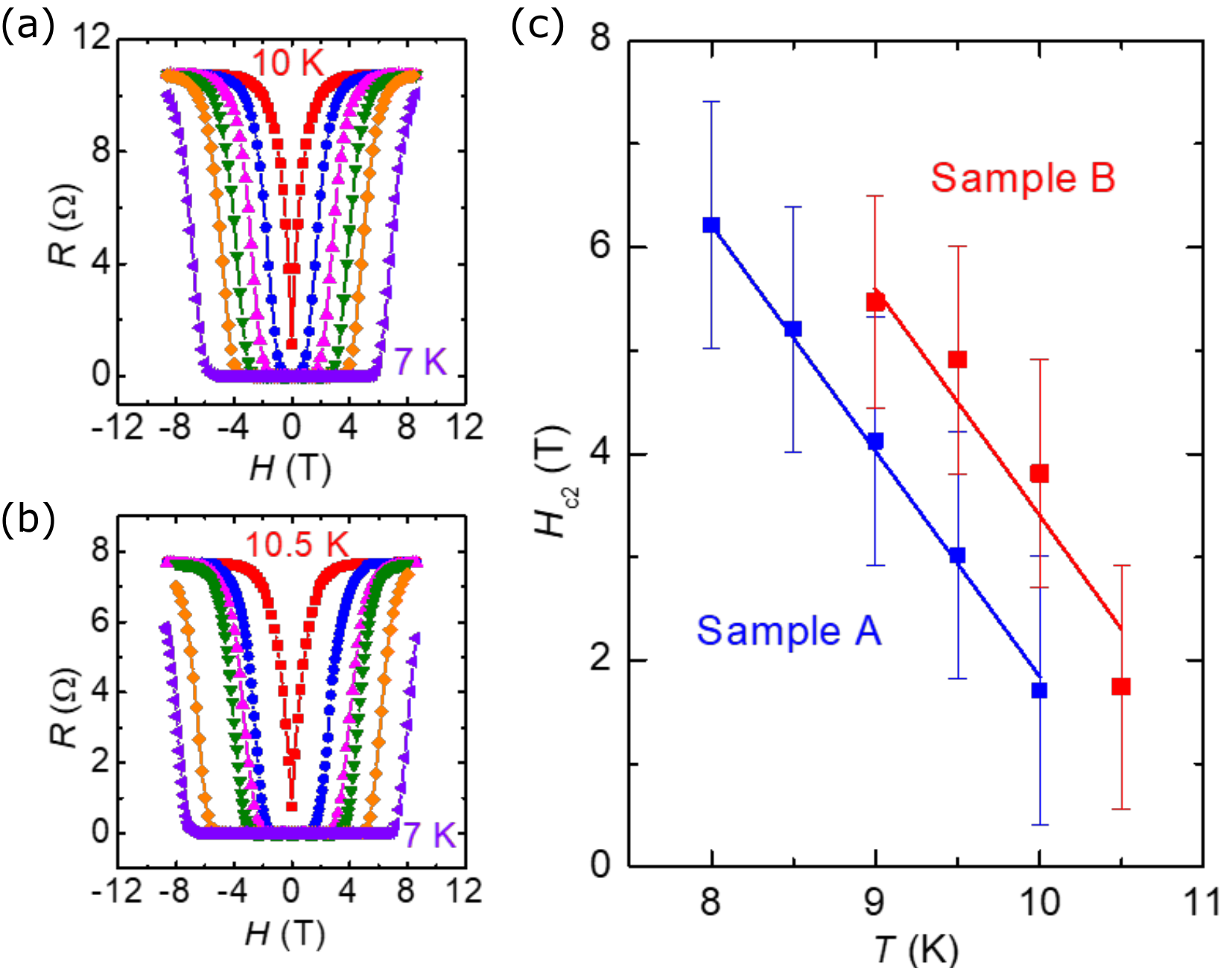}
	\caption{Magnetic-field dependence of the resistance, $R(H)$, for (a) Sample~A at 7, 8, 8.5, 9, 9.5, and 10~K and (b) Sample~B at 7, 8, 9, 9.5, 10, and 10.5~K. (c) Temperature dependence of the extracted upper critical field $H_{\mathrm{c2}}(T)$ for Samples~A and B.}    
	\label{fig_3}
\end{figure}

We measured the magnetoresistance below $T_{\mathrm{c}}$ [Figs.~3(a) and 3(b)] to determine $H_{\mathrm{c2}}(T)$. The residual-V shunting contribution was removed using the same parallel-conduction model and a physically motivated range of $\rho_{\mathrm{V_3Si}}^{\mathrm{N}}$ (see the Supplementary Material), with $H_{\mathrm{c2}}(T)$ defined by $G_{\mathrm{V_3Si}}\!\left(T,H_{\mathrm{c2}}\right)=2G_{\mathrm{V_3Si}}^{\mathrm{N}}$, equivalent to 50\% of the normal-state silicide resistance. The resulting $H_{\mathrm{c2}}(T)$ values are shown in Fig.~3(c). Each point is the midpoint of the minimum and maximum values obtained over the assumed $\rho_{\mathrm{V_3Si}}^{\mathrm{N}}$ range, with error bars given by half their difference. The zero-temperature upper critical field $H_{\mathrm{c2}}(0)$ was estimated using the orbital-limit Werthamer-Helfand-Hohenberg (WHH) expression as \cite{Werthamer1966,Zhang2021}

\begin{equation}
H_{c2}(0)
=
-\frac{\pi^{2}}{8e^{\gamma}}\,T_{\mathrm{c}}(H=0)
\left.\frac{dH_{\mathrm{c2}}(T)}{dT}\right|_{T=T_{\mathrm{c}}(H=0)},
\end{equation}
where the spin-paramagnetic and spin-orbit scattering effects are neglected. In Eq.~(1), $\gamma\approx0.577$ is the Euler--Mascheroni constant, and $H$ denotes the magnetic field. The slope near $T_{\mathrm{c}}$, $\left.dH_{\mathrm{c2}}/dT\right|_{T_{\mathrm{c}}}$, was estimated from a linear fit to the $H_{\mathrm{c2}}(T)$ data near $T_{\mathrm{c}}$. Because the extracted $H_{\mathrm{c2}}(T)$ values depend on the assumed $\rho_{\mathrm{V_3Si}}^{\mathrm{N}}$, the resulting slopes and $H_{\mathrm{c2}}(0)$ values also vary. The solid lines in Fig.~3(c) represent central fits constructed by averaging the slopes and intercepts obtained for the lower and upper bounds of the assumed resistivity range. Using Eq.~(1), we obtain $H_{\mathrm{c2}}(0)=18.1\pm0.7$ and $19.7\pm1.7$~T for Samples~A and B, respectively, where the uncertainties arise from the assumed range of $\rho_{\mathrm{V_3Si}}^{\mathrm{N}}$ (see the Supplementary Material). These values lie below the corresponding Pauli limits of $21.9\pm0.7$ and $23.4\pm0.6$~T \cite{clogston1962,chandrasekhar1962,Orlando1979}, supporting the use of Eq.~(1) and suggesting predominantly orbital pair breaking. Our extracted $H_{\mathrm{c2}}(0)$ values are close to the $\sim20$~T reported for a $\sim50$-nm-thick V$_3$Si layer on SOI \cite{Zhang2021}, indicating that high $H_{\mathrm{c2}}$ is retained in the reduced-thickness regime. Although lower than the 23.5~T reported for the 0.5-mm-diameter V$_3$Si/V wire in Ref.~\onlinecite{Otto1969}, these values still demonstrate robust superconductivity under substantial magnetic fields. This characteristic supports further investigation of reduced-thickness V$_3$Si-based films for superconducting components intended to operate in finite magnetic fields, including applications in hybrid superconductor--semiconductor platforms and spin-based circuits \cite{Kroll2018}. The Ginzburg–Landau coherence length at zero temperature can be estimated as \cite{Petrenko2022} $\xi_{\mathrm{GL}}(0) = \sqrt{\Phi_0/{2\pi H_{\mathrm{c2}}(0)}} \approx 4.3 \pm 0.1$ nm ($4.1 \pm 0.2$ nm) for Sample A (B), where $\Phi_0 = h/2e$ is the magnetic flux quantum, with $h$ the Planck's constant and $e$ the electron charge. Because the layer thickness remains several times larger than $\xi_{\mathrm{GL}}(0)$, the superconductivity in the V$_3$Si-containing silicide layers is three-dimensional rather than two-dimensional. The BCS coherence length, which characterizes the spatial extent of a Cooper pair in the clean limit is given by
$\xi_0=\hbar v_{\mathrm{F}}/[\pi\Delta(0)]$, where $v_{\mathrm{F}}$ is the Fermi velocity and
$\Delta(0)=1.76k_{\mathrm{B}}T_{\mathrm{c}}$ is the zero-temperature superconducting energy gap within the weak-coupling BCS approximation \cite{Tinkham2004}. Using
$v_{\mathrm{F}}\sim2\times10^{5}~\mathrm{m/s}$ \cite{Orlando1979}, we obtain
$\xi_0\approx23.3\pm0.8$ and $21.7\pm0.6$~nm
for Samples~A and B, respectively. The extracted $\xi_{\mathrm{GL}}(0)$ for both films is significantly smaller than the corresponding $\xi_0$, suggesting that the films are closer to the dirty limit than to the clean limit. Using an estimated zero-temperature dirty-limit penetration depth of $\lambda(0)\sim 100$ nm \cite{Orlando1979,Kogan2020}, we obtain the Ginzburg-Landau parameter $ \kappa = \lambda(0)/\xi_{\mathrm{GL}}(0)\sim 24 \gg 1/\sqrt{2}$, indicating that our V$_3$Si-containing silicide layers fall well within the type-II regime \cite{Tinkham2004}.

\begin{figure}

\includegraphics[width=1\linewidth]{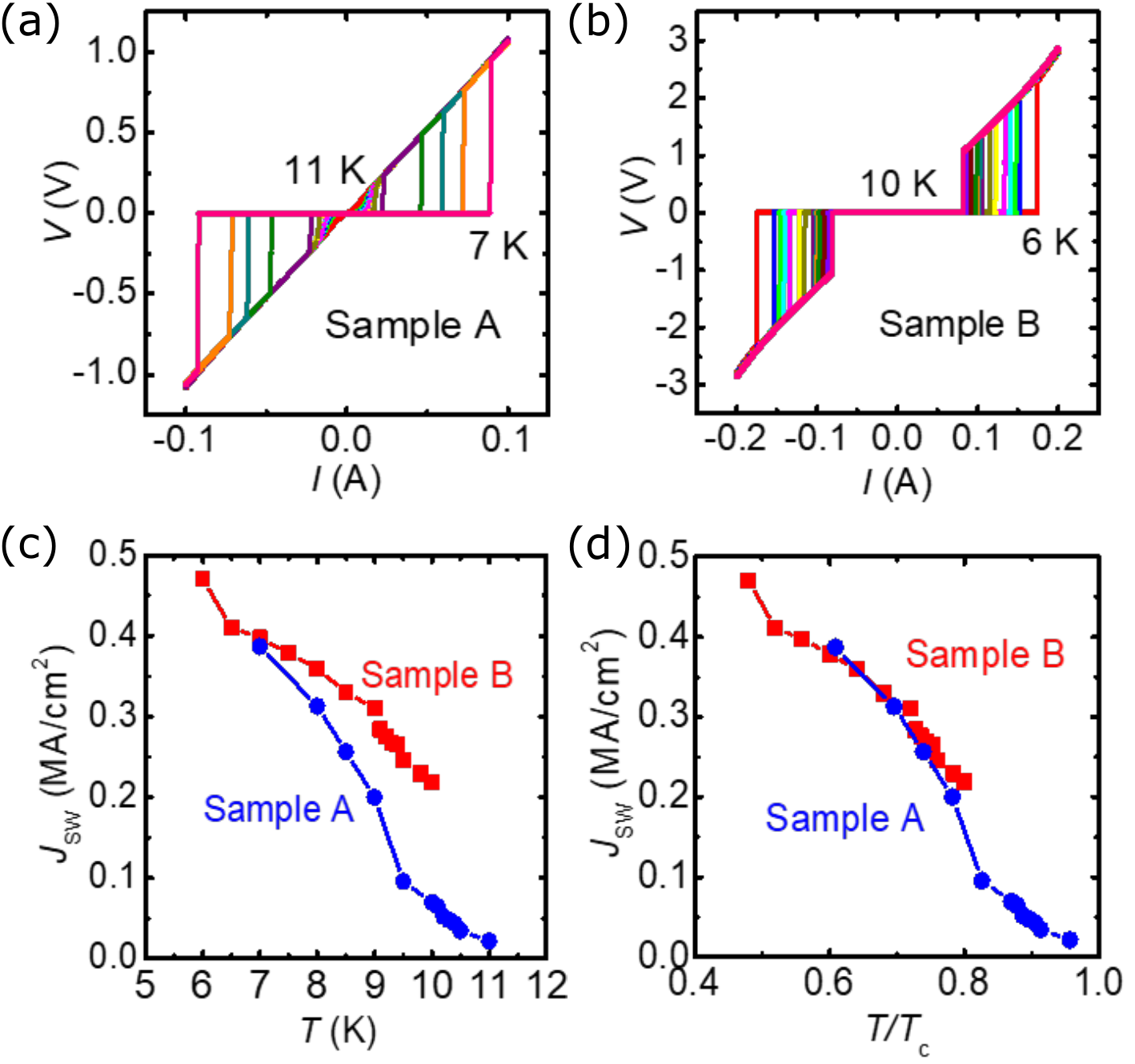}
	\caption{(a) $I$--$V$ characteristics of Sample A measured at various temperatures. Measurements were performed at 11, 10.5, 10.4, 10.3, 10.2, 10.1, 10, 9.5, 9, 8.5, 8, and 7 K. (b) I-V characteristics of Sample B. Measurements were performed at 10, 9.8, 9.5, 9.4, 9.3, 9.2, 9.1, 9, 8.5, 8, 7.5, 7, 6.5, and 6 K. (c) Temperature dependence of the switching current density $J_{\mathrm{sw}}(T)$ for both samples. (d) Switching current density as a function of reduced temperature $T/T_{\mathrm{c}}$ for both samples.}
    
	\label{fig_4}
\end{figure}


Figures~4(a) and~4(b) show the zero-field $I$--$V$ characteristics of Samples~A and B, while Figs.~4(c) and~4(d) show $J_{\mathrm{sw}}$ versus $T$ and $T/T_{\mathrm{c}}$. Here, $J_{\mathrm{sw}}$ is the current density at which the voltage switches abruptly from zero to a finite value. Before switching, the superconducting silicide layer provides an effectively zero-resistance path, so current through the residual V overlayer is negligible. Thus, the measured $J_{\mathrm{sw}}$ reasonably reflects the current-carrying capability of the V$_3$Si-containing silicide layer under self-field conditions. Because the estimated 22- and 37-nm layer thicknesses are upper bounds on the V$_3$Si thicknesses, we obtain a lower bound of $J_{\mathrm{sw}}(7~\mathrm{K})\approx4\times10^{5}~\mathrm{A/cm^2}$ for both samples. Although below the $\sim7\times10^{5}~\mathrm{A/cm^2}$ reported for the $\sim50$-nm-thick V$_3$Si film in Ref.~\onlinecite{Zhang2021}, this value still indicates substantial current-carrying capability in the reduced-thickness regime. Because this estimate represents a lower bound, the actual $J_{\mathrm{sw}}$ may be higher. Together with the relatively high $H_{\mathrm{c2}}(0)$ values, the direct formation of reduced-thickness V$_3$Si-containing silicide layers on SOI motivates further investigation for silicon-based cryogenic and superconducting devices. However, the present $730\,^{\circ}\mathrm{C}$ silicidation process is incompatible with conventional CMOS back-end processing involving Cu interconnects and low-$k$ dielectrics. Possible integration routes include forming and isolating the V$_3$Si-based silicide layer before metallization or developing lower-thermal-budget annealing processes. Achieving high-quality V$_3$Si below $\sim$ $400\,^{\circ}\mathrm{C}$ would improve its integration prospects, although subsequent-process compatibility and vanadium contamination remain important challenges.


In conclusion, we have extended SOI-based silicidation to grow reduced-thickness superconducting V$_3$Si-containing silicide layers on SOI substrates, with estimated reacted-layer thicknesses of $\sim22$ and $\sim37$~nm, which represent upper bounds on the thicknesses of the V$_3$Si phase. Despite the substantial thickness reduction, the films retain $T_{\mathrm{c}}\sim11$--13~K, $H_{\mathrm{c2}}(0)\sim18$--20~T, and a lower-bound $J_{\mathrm{sw}}\sim4\times10^{5}~\mathrm{A/cm^2}$ at 7~K, while the estimated Ginzburg-Landau parameter places both films in the deep type-II regime. These results demonstrate that the characteristic superconducting performance of SOI-derived V$_3$Si-containing silicide layers remains robust in the reduced-thickness regime. They further motivate the investigation of reduced-thickness V$_3$Si-based silicide layers on SOI for future cryogenic and superconducting device applications. An important next step will be to develop an effective method for removing the residual V overlayer, thereby providing direct access to the underlying V$_3$Si-containing silicide layer and facilitating subsequent device fabrication. Future work will also investigate lithographically patterned structures, including narrow superconducting lines and other device geometries.

\section*{Supplementary Material}

See the Supplementary Material for additional details on the annealing-temperature optimization, the parallel-conduction analysis and extraction of $T_{\mathrm{c}}$, and the determination of $H_{\mathrm{c2}}(T)$ and $H_{\mathrm{c2}}(0)$ for the V$_3$Si-containing silicide layers.

\begin{acknowledgments}
We thank Prof. Juhn-Jong Lin for providing access to experimental equipment and for valuable discussions. We are also grateful to Prof. Pertti Hakonen for helpful discussions. The authors acknowledge the use of the HRTEM facilities at the Instrument Center of National Tsing Hua University, Taiwan. This work was supported by the National Science and Technology Council of Taiwan under Grant Nos. 112-2221-E-A49-168-MY3 and 114-2221-E-A49-198-MY3 (Y.J.L.), 114-2112-M-030-003-MY3 (S.P.C.), and 113-2112-M-A49-036, 113-2627-M-A49-001, 114-2112-M-A49-012, 114-2627-M-A49-001, and 114-2119-M-007-011 (S.S.Y.). 
\end{acknowledgments}

\section*{author declarations}
\noindent\textbf{Conflict of interest} 

The authors have no conflicts to disclose.\\


\noindent\textbf{DATA AVAILABILITY STATEMENT}

The data that support the findings of this study are available from the corresponding author upon reasonable request.\\

\noindent\textbf{REFERENCES}


\bibliography{V3Si}



\end{document}